\documentclass[AMA,STIX2COL]{MRM}
\usepackage{amsfonts}
\usepackage{epstopdf}
\usepackage{siunitx}
\usepackage{bbm}

\setcitestyle{numbers}
\renewcommand{\cite}[1]{[\citenum{#1}]}

\articletype{Article Type}%

\begin{document}

\title{Assessing Distributional Neural Networks for Uncertainty-Aware Diffusion MRI Parameter Estimation}

\author[1,2,3,4]{Nicola Casali}{\orcid{0009-0007-6800-5341}}
\author[3,4]{Paddy J. Slator}{\orcid{0000-0001-6967-989X}}
\author[5]{Matteo Figini}{\orcid{0000-0002-8238-2262
}}
\author[1]{Giovanna Rizzo}{\orcid{0000-0002-6341-1304}}
\author[1,2]{Giuseppe Baselli}{\orcid{0000-0003-2978-1704}}
\author[1]{Alessandro Brusaferri*}{\orcid{0000-0003-0838-9826}}
\author[1]{Alfonso Mastropietro*}{\orcid{0000-0003-3358-7111}}

\authormark{N. CASALI \textsc{et al}}

\address[1]{\orgname{Istituto di Sistemi e Tecnologie Industriali Intelligenti per il Manifatturiero Avanzato, Consiglio Nazionale delle Ricerche}, \orgaddress{\city{Milan}, \postcode{20133}, \country{Italy}}}

\address[2]{\orgname{Politecnico di Milano}, \orgaddress{\city{Milan}, \postcode{20133}, \country{Italy}}}

\address[3]{\orgdiv{Cardiff University Brain Research Imaging
Centre}, \orgname{Cardiff University}, \orgaddress{\city{Cardiff}, \country{United Kingdom}}}

\address[4]{\orgdiv{School of Computational and Mathematical Sciences}, \orgname{Cardiff University}, \orgaddress{\city{Cardiff}, \country{United Kingdom}}}

\address[5]{\orgdiv{Hawkes Institute and Department of
Computer Science}, \orgname{University College London}, \orgaddress{\city{London}, \country{United Kingdom}}}

\corres{Alfonso Mastropietro, Istituto di Sistemi e Tecnologie Industriali Intelligenti per il Manifatturiero Avanzato, Consiglio Nazionale delle Ricerche, Milan, 20133, Italy. \email{alfonso.mastropietro@stiima.cnr.it}}

\finfo{This work was partially supported by \fundingAgency{the Italian MUR under the program PRIN 2022 (project NINFEA 2022MXW52Y).} grant \fundingNumber{CUP B53C24006690006}}

\abstract[Abstract]{
\fontsize{10pt}{12.5pt}\selectfont
\section{Purpose} To systematically assess probabilistic deep learning approaches for uncertainty-aware diffusion MRI (dMRI) parameter estimation across biophysical models with different levels of complexity and parameter identifiability.
\section{Methods} Mixture Density Networks (MDNs) and Normalizing Flows (NFs) were systematically compared within a common experimental framework across five biophysical models: Ball-Ball-T2, Ball-Zeppelin-T2, Zeppelin-Zeppelin-T2, Ball-Stick, and SANDI. Models were trained on simulated data using systematic hyperparameter optimization with Optuna and evaluated on synthetic data and in vivo acquisitions of human muscle and brain. Performance was assessed using complementary metrics of parameter estimation accuracy, posterior calibration, sharpness, and overall probabilistic quality.

\section{Results} Probabilistic DNNs achieved parameter estimation accuracy comparable to deterministic networks while additionally providing uncertainty estimates. Across the investigated biophysical models, MDNs and NFs yielded similar performance in terms of marginal calibration, sharpness, and overall probabilistic quality, with differences depending on model complexity and parameter identifiability.

\section{Conclusion} This study provides a systematic cross-model assessment of probabilistic DNNs for uncertainty-aware dMRI parameter estimation. MDNs achieved comparable marginal uncertainty quantification to NFs at substantially lower computational cost, supporting their use as an efficient and practical choice for voxel-wise, parameter-wise uncertainty estimation.
}
\keywords{deep learning, uncertainty quantification, diffusion MRI, skeletal muscle, brain, microstructure, mixture density network, normalizing flow}

\maketitle
\footnotetext{*Alfonso Mastropietro and Alessandro Brusaferri contributed equally to this work.}
\footnotetext{\textbf{Abbreviations:}~IVIM, Intravoxel Incoherent Motion; DW, Diffusion Weighted; MLP, Multilayer Perceptron; UQ, Uncertainty Quantification; DE, Deep Ensemble; MRI, Magnetic Resonance Imaging; MDN, Mixture Density Network; NF, Normalizing Flow; Masked Autoregressive Flows, MAF; Masked Autoencoder for
Distribution Estimation, MADE; MdAE, Median Absolute Error; CRPS, Continuous Ranked Probability Score; PI, Prediction Interval; PICP, Prediction Interval Coverage Probability; PINAW, Prediction Interval Normalized Average Width; MISCAL, Miscalibration Area; SNR, Signal-to-Noise Ratio; RMSE, Root-Mean-Square Error; Limits of Agreement, LoA; Lin’s Concordance Correlation Coefficient, CCC. }

\section{Introduction}\label{sec1}

Diffusion magnetic resonance imaging (dMRI) is a non-invasive imaging technique that provides insights into tissue microstructure by probing water diffusion within biological tissues \cite{cercignani2018brain}. By fitting biophysical models to diffusion-weighted signals acquired in each voxel, quantitative microstructural parameters can be estimated, including diffusivities, compartment volume fractions, and fibre orientations \cite{karimi2024diffusion,novikov2019quantifying}.

Parameter estimation is traditionally performed using non-linear least squares (NLLS) or maximum likelihood optimization \cite{veraart2013weighted,epstein2022choice}, but these approaches are computationally demanding and sensitive to noise, initialization, and the non-convexity of multi-compartment models \cite{gyori2022training}. Consequently, parameter estimates may become inaccurate or unstable, particularly for complex biophysical models \cite{grussu2021deep,jelescu2016degeneracy}. Deep Neural Networks (DNNs) have emerged as an alternative strategy to accelerate dMRI fitting and have demonstrated improved performance compared with conventional approaches \cite{barbieri2020deep, de2021neural}. DNNs have been extensively applied to a wide range of biophysical models (see Karimi et al. \cite{karimi2024diffusion} for a comprehensive review), including intravoxel incoherent motion (IVIM) models \cite{bertleff2017diffusion,barbieri2020deep,kaandorp2023deep, mastropietro2022supervised}, diffusion-relaxation models of white matter microstructure \cite{de2021neural,grussu2021deep}, and spherical mean techniques \cite{gyori2022training}.

However, these fitting approaches are typically deterministic, providing only point estimates of model parameters and therefore lacking information about the associated uncertainty. Quantifying uncertainty is particularly important in dMRI because parameter estimates are influenced by multiple sources of variability, including measurement noise, model mismatch, and limited signal-to-noise ratio \cite{consagra2025deep}. Uncertainty estimation can provide confidence measures for inferred parameters \cite{jones2008tractography}, characterize noise effects, and support acquisition optimization \cite{alexander2008general}. Moreover, many biophysical models exhibit parameter degeneracies, where different combinations of parameters can generate similar diffusion signals, resulting in non-identifiable or ambiguous solutions  \cite{jelescu2016degeneracy}. In such cases, estimating the posterior distribution of the model parameters given the observed data not only quantifies the confidence in the inferred parameters but also supports the identification of potential degeneracies through multimodal posterior distributions \cite{jallais2024introducing}.

Bayesian inference offers a principled framework for estimating posterior distributions over model parameters and has therefore been increasingly explored in dMRI. Previous approaches have relied on methods such as Variational Bayes \cite{kaden2012nonparametric, chappell2008variational} and Markov Chain Monte Carlo (MCMC) sampling \cite{metropolis1953equation}. Nevertheless, these methods remain computationally expensive and are often infeasible, particularly when applied to high-dimensional parameter spaces, large-scale datasets, or complex multi-compartment models. Furthermore, MCMC approaches often require an adjustment and tuning specific to each model, particularly in the
choice of proposals, burn-in length, thinning, and the number of samples to store, limiting their practical application \cite{harms2018robust,gong2026microstructure}.

Simulation-based inference (SBI) provides an alternative framework for approximating posterior distributions by training probabilistic DNNs on simulated data generated from forward parametric models \cite{cranmer2020frontier}.
One of the earliest approaches of SBI for dMRI was proposed by Zhang et al. \cite{zhang2019implicit} by introducing a Mean-Variance Estimator (MVE) for IVIM parameter estimation, trained on simulated diffusion signals to predict a Gaussian approximation to the parameter posterior distribution. Although this approach enabled voxel-wise uncertainty estimation, the unimodal Gaussian assumption limits its ability to represent complex posterior distributions arising from parameter degeneracies. To increase the flexibility of the predicted distributions, Karimi et al. \cite{10.1162/imag_a_00088} proposed Mixture Density Networks (MDNs) for multi-tensor diffusion fitting, allowing multimodal parameter distributions to be represented. MDNs have subsequently been applied to other dMRI models; for example, Consagra et al. \cite{consagra2025deep} used probabilistic regression based on MDNs for multi-fibre diffusion parameter estimation, while Casali et al. \cite{casali2026comprehensive} combined MDNs and Deep Ensembles (DE) for IVIM parameter estimation.

Jallais and Palombo introduced the $\mu$GUIDE framework \cite{jallais2021inverting,jallais2024introducing}, leveraging flexible Normalizing Flows (NF) for posterior estimation across multiple biophysical models of brain microstructure. Similarly, Manzano-Patrón et al. \cite{manzano2025uncertainty} employed NFs to quantify uncertainty in fibre orientation estimation from dMRI using parametric spherical deconvolution models.

Despite the growing interest in Uncertainty Quantification (UQ) in dMRI, the existing literature remains fragmented across probabilistic architectures, biophysical models, and evaluation protocols. Furthermore, previous studies have often assessed uncertainty quality through limited analyses, relying on qualitative inspection of posterior distributions rather than comprehensive quantitative evaluation.

This work aims to support the adoption of probabilistic fitting approaches for dMRI fitting by providing a systematic comparison of two widely used probabilistic DNNs regressors (i.e. MDN and NF). To rigorously evaluate both parameter estimation performance and uncertainty quality, we employ complementary probabilistic evaluation metrics that extend beyond conventional accuracy measures, assessing posterior calibration and sharpness. These aspects remain largely underexplored in dMRI, despite being essential for characterizing the reliability and informativeness of probabilistic predictions.

Specifically, we provide a unified comparison of representative probabilistic architectures, including NF-based approaches (with $\mu$GUIDE as a representative framework) and MDNs, under a common experimental setting. This enables a systematic investigation of the trade-off between marginal posterior flexibility and model complexity, assessing whether the increased expressiveness of NFs consistently provides practical advantages over simpler probabilistic architectures or whether these benefits are offset by higher computational and memory requirements, increased architectural complexity, and greater sensitivity to optimization choices \cite{xu2023normalizing}.

We assess these approaches across a diverse set of dMRI models spanning different tissue types and levels of model complexity. These include diffusion–relaxation models ranging from simple isotropic compartments (Ball-Ball-T2) to more complex anisotropic configurations (ball–Zeppelin-T2 and Zeppelin–Zeppelin-T2) \cite{panagiotaki2012compartment,figini2026combined}, as well as microstructure models with two and three compartments (Ball-Stick \cite{behrens2003characterization} and SANDI \cite{palombo2020sandi}). Validation is performed using synthetic datasets and complemented by qualitative in vivo experiments on a human leg dataset and a healthy brain scan.

\section{Theory}
\label{sec1}
%\subsection{Problem formulation}
% proposta di suddivisione delle sottosezioni
\subsection{Point estimation of dMRI parameters}

The goal of dMRI parameter estimation is to infer the tissue microstructural parameters $\boldsymbol{\theta}$ from the measured diffusion-weighted signal $\mathbf{x}\in\mathbb{R}^{M}$. Their relationship is described by a biophysical forward model \cite{jallais2024introducing}:

\begin{equation}
\tilde{\mathbf{x}} = M(\boldsymbol{\theta}),
\end{equation}

where $M(\cdot)$ predicts the noise-free diffusion signal corresponding to $\boldsymbol{\theta}$.

Conventional approaches estimate the tissue parameters by fitting the forward model to the measured signal through maximum likelihood:
\begin{equation}
\arg\max_{\boldsymbol{\theta}}
\mathcal{L}
(M(\boldsymbol{\theta})|\mathbf{x}),
\end{equation}

where $\mathcal{L}$ denotes the likelihood function.

Alternatively, neural network regression learns a mapping $f_{\phi}(\mathbf{x})$ from the diffusion signal to the tissue parameters using training pairs $(\mathbf{x},\boldsymbol{\theta}^{\mathrm{GT}})$. Under a Gaussian likelihood assumption, training is equivalent to minimizing the mean squared error:

\begin{equation}
\arg\min_{\phi}
\sum_{i=1}^{N}
\left|
f_{\phi}(\mathbf{x}_i)-\boldsymbol{\theta}_{i}^{\mathrm{GT}}
\right|_2^2.
\end{equation}

Both conventional fitting and deterministic neural networks produce a single point estimate of the tissue parameters without explicitly quantifying estimation uncertainty.
\subsection{Probabilistic estimation of dMRI parameters}

A more general formulation of the regression problem aims to estimate the full conditional distribution of the tissue parameters given the observed diffusion signal:
\begin{equation}
p(\boldsymbol{\theta}|\mathbf{x}),
\end{equation}
rather than predicting summary statistics, such as the mean or median. This probabilistic regression framework provides a richer characterization of the inverse problem by quantifying uncertainty in the estimated parameters and supporting multimodal solutions when multiple tissue configurations are compatible with the observed signal.

Within a neural network framework, probabilistic regression can be achieved through neural density estimators that parameterize a conditional density distribution:
\begin{equation}
q_{\phi}(\boldsymbol{\theta}|\mathbf{x}),
\end{equation}
where $q_{\phi}$ represents a neural approximation of the target posterior distribution. Rather than minimizing a regression loss such as the MSE, the network parameters are learned by maximizing the conditional log-likelihood of the density model:
\begin{equation}
\hat{\phi}
=
\arg\max_{\phi}
\sum_{i=1}^{N}
\log
q_{\phi}
(\boldsymbol{\theta}_{i}^{\mathrm{GT}}|\mathbf{x}_i)
\end{equation}

The flexibility of probabilistic regression depends on the choice of conditional density estimator. Simple implementations may assume a unimodal Gaussian distribution, whereas more expressive approaches employ mixture models or invertible transformations to represent complex and potentially multimodal conditional distributions.

\subsection{Flexible Neural Posterior Estimation}

The conditional density $q_{\phi}(\boldsymbol{\theta}|\mathbf{x})$ introduced above can be parameterized using different families of neural density estimators. In this work, we investigate two representative classes of approaches, namely Mixture Density Networks (MDNs) and Normalizing Flows (NFs), described in the following subsections.

\subsubsection{Mixture Density Networks}
\label{sec:mdn}

MDNs \cite{bishop1994mixture} model the conditional density
$q_{\phi}(\boldsymbol{\theta}|\mathbf{x})$
as a weighted mixture of parametric distribution components, enabling the representation of complex and potentially multimodal posterior distributions while retaining tractable likelihood evaluation. Different choices of mixture components can be adopted depending on the application. In this work, we focus on Gaussian components, leaving the exploration of alternative parameterizations to future studies.
Hence, the posterior approximation is expressed as
\begin{equation}
q_{\phi}(\boldsymbol{\theta}|\mathbf{x})
=
\sum_{k=1}^{K}
\pi_k(\mathbf{x})
\,
\mathcal{N}
\left(
\boldsymbol{\theta}
\mid
\boldsymbol{\mu}_k(\mathbf{x}),
\mathrm{diag}\!\left(\boldsymbol{\sigma}_k^2(\mathbf{x})\right)
\right),
\label{eq:mdn}
\end{equation}
where $K$ denotes the number of Gaussian mixture components. Each mixture component is characterized by a mixture weight $\pi_k(\mathbf{x})\in(0,1)$, satisfying
$\sum_{k=1}^{K}\pi_k(\mathbf{x})=1$, a mean vector
$\boldsymbol{\mu}_k(\mathbf{x})\in\mathbb{R}^{P}$, and a diagonal covariance matrix parameterized by the variance vector
$\boldsymbol{\sigma}_k^2(\mathbf{x})\in\mathbb{R}_{+}^{P}$, with $P$ representing the number of tissue parameters to be estimated.

More generally, both the number of mixture components $K$ and the choice of the component distribution are hyperparameters of the model. While Gaussian mixtures are the most common choice, alternative distributions, such as Student's \emph{t} mixtures, may offer increased robustness to heavy-tailed or outlier-prone target distributions. In this work, we restrict our attention to Gaussian mixture components, leaving the investigation of alternative mixture families and their potential benefits for future work.

The mixture weights, means, and variances are predicted by the neural network conditioned on the observed diffusion signal. 
The network parameters are optimized by minimizing the negative log-likelihood loss introduced in the previous subsection.

\subsubsection{Normalizing Flows}
\label{sec:nf}

NF parameterize the conditional density
$q_{\phi}(\boldsymbol{\theta}|\mathbf{x})$
through a sequence of invertible and differentiable transformations mapping the target parameters to a latent representation following a simple base distribution  \cite{papamakarios2021normalizing}. This enables the representation of highly flexible posterior distributions while retaining exact likelihood evaluation.

Specifically:
\begin{equation}
\mathbf{z}
=
g_{\phi}
(\boldsymbol{\theta};\mathbf{x}),
\end{equation}
where $g_{\phi}$ denotes an invertible transformation conditioned on the observed diffusion signal, and $\mathbf{z}$ follows a simple base distribution, typically a standard multivariate Gaussian.

Applying the change-of-variables theorem, the conditional density can be evaluated as

\begin{equation}
q_{\phi}(\boldsymbol{\theta}|\mathbf{x})
=
p(\mathbf{z})
\left|
\det
J_{g_{\phi}}
(\boldsymbol{\theta};\mathbf{x})
\right|,
\end{equation}

where $p(\mathbf{z})$ denotes the base distribution and
$J_{g_{\phi}}(\boldsymbol{\theta};\mathbf{x})$
is the Jacobian matrix of the transformation.

Posterior samples are generated by first sampling from the base distribution and subsequently applying the inverse transformation,

\begin{equation}
\boldsymbol{\theta}
=
g_{\phi}^{-1}
(\mathbf{z};\mathbf{x}).
\end{equation}

To increase the flexibility of the posterior approximation, the overall transformation is constructed as a composition of multiple invertible mappings,
\begin{equation}
g_{\phi}
=
g_{1}
\circ
g_{2}
\circ
\dots
\circ
g_{L},
\end{equation}
where $L$ denotes the number of flow transformations. Since invertible transformations are closed under composition, stacking multiple flow layers enables the representation of increasingly complex posterior distributions while maintaining tractable likelihood evaluation.

Following the $\mu$GUIDE framework \cite{jallais2024introducing}, we adopt Masked Autoregressive Flows (MAFs) \cite{papamakarios2017masked} as the neural density estimator. In MAF, each invertible transformation is parameterized by a Masked Autoencoder for Distribution Estimation (MADE) \cite{germain2015made}, whose autoregressive structure factorizes the posterior distribution as
\begin{equation}
q_{\phi}(\boldsymbol{\theta}|\mathbf{x})
=
\prod_{j=1}^{P}
q_{\phi}
(\theta_j|\boldsymbol{\theta}_{<j},\mathbf{x}),
\end{equation}
where $\boldsymbol{\theta}_{<j}$ denotes the subset of parameters preceding $\theta_j$ according to the chosen ordering. The autoregressive dependency is enforced through binary masking of the network connections, ensuring that each factor depends only on previously generated parameters and the observed diffusion signal. Multiple MADE-based transformations are sequentially composed to form the complete MAF architecture.

The MAF models the full joint posterior distribution over all parameters, thereby accounting for their dependencies. However, all subsequent evaluations of parameter estimation and uncertainty are performed on the marginal posterior distribution of each parameter individually, obtained by marginalizing the joint posterior over the remaining parameters.

\section{Methods}
\subsection{Biophysical Models}
To assess the generalizability of probabilistic neural networks, five models were selected to span increasing levels of model complexity and parameter dimensionality, as well as different biophysical formulations and anatomical applications, including diffusion–relaxation models (i.e. Ball--Ball--$T_2$, Ball--Zeppelin--$T_2$, and Zeppelin--Zeppelin--$T_2$) suitable for skeletal muscle characterization \cite{figini2026combined} and microstructure models used for brain characterization(i.e Ball--Stick \cite{behrens2003characterization} and SANDI \cite{palombo2020sandi}). The free parameters of each model are reported in Table S1.

\subsubsection{Ball--Ball--$T_2$}
The Ball--Ball--$T_2$ (B-B) model extends the IVIM model \cite{jerome2016extended} by representing the signal as a combination of two isotropic compartments (Balls), corresponding to vascular pseudo-diffusion and tissue diffusion~\cite{panagiotaki2012compartment}:
\begin{equation}
\begin{aligned}
S(b,TE)=S_0\Big[&
f_v e^{-bD_v}e^{-TE/T_{2v}}\\
+&
(1-f_v)e^{-bD_t}e^{-TE/T_{2t}}
\Big].
\end{aligned}
\end{equation}
Here, $f_v$ denotes the vascular fraction, $D_v$ and $D_t$ are the compartment diffusivities, and $T_{2v}$ and $T_{2t}$ are the corresponding relaxation times.
\subsubsection{Ball--Zeppelin--$T_2$}
The Ball--Zeppelin--$T_2$ (B-Z) model extends the previous formulation by replacing the tissue Ball compartment with an anisotropic Zeppelin compartment. The signal is:
\begin{equation}
\begin{aligned}
S(b,TE)=S_0\Big[&
f_v e^{-bD_v}e^{-TE/T_{2v}}\\
&+
(1-f_v)
e^{-b\mathbf{g}^{T}\mathbf{D}_t\mathbf{g}}
e^{-TE/T{2_t}}
\Big].
\end{aligned}
\end{equation}
where $\mathbf{D}_t$ is an axially symmetric diffusion tensor described by $D_{\parallel t}$ and $D_{\perp t}$, with the principal
eigenvector (main diffusion direction) defined by angles $\theta$ (polar) and $\phi$ (azimuth).
\subsubsection{Zeppelin--Zeppelin--$T_2$}
The Zeppelin--Zeppelin--$T_2$ (Z-Z) model describes the signal as a mixture of two anisotropic Zeppelin compartments sharing the same principal orientation:
\begin{equation}
\begin{aligned}
S(b,TE)=S_0\Big[&
f_v
e^{-b\mathbf{g}^{T}\mathbf{D}_v\mathbf{g}}
e^{-TE/T{2_v}}\\
&+
(1-f_v)
e^{-b\mathbf{g}^{T}\mathbf{D}_t\mathbf{g}}
e^{-TE/T{2_t}}
\Big].
\end{aligned}
\end{equation}
Each tensor is characterized by axial and radial diffusivities.
In models with anisotropy, to evaluate fibre orientation estimates, spherical coordinates ($\theta$, $\phi$) were converted to Cartesian unit vectors. Since diffusion orientations are antipodally symmetric, the estimated direction was aligned with the ground-truth orientation by flipping its sign whenever the scalar product between the estimated and true vectors was negative.

In the anisotropic models, the transverse diffusivity parameters $D_{\perp t}$ and $D_{\perp v}$ were fitted as dimensionless quantities, representing the fraction of diffusivity perpendicular to the principal diffusion direction.
\subsubsection{Ball--Stick}
The Ball--Stick model~\cite{behrens2003characterization} represents white matter as a combination of an intra-neurite Stick compartment and an isotropic extra-neurite Ball compartment. The signal is expressed as:

\begin{equation}
S(b)=S_0\left[
f_{\mathrm{in}}S_{\mathrm{Stick}}(b;D_{\parallel})
+
(1-f_{\mathrm{in}})e^{-bD_e}
\right],
\end{equation}

where $f_{\mathrm{in}}$ is the intra-neurite fraction, $D_{in}$ is the Stick axial diffusivity, and $D_e$ is the extra-neurite diffusivity.
\subsubsection{SANDI}
The Soma and Neurite Density Imaging (SANDI) model~\cite{palombo2020sandi} describes grey matter microstructure using three compartments: a Sphere compartment representing soma, a Stick compartment representing neurites, and an isotropic Ball compartment representing the extra-cellular space.
\begin{equation}
\begin{aligned}
S(b)=S_0\Big[&
f_s S_{\mathrm{Sphere}}(b;D_s,R_s)
+
f_{\mathrm{in}}S_{\mathrm{Stick}}(b;D_{\mathrm{in}})\\
&+
(1-f_s-f_{\mathrm{in}})e^{-bD_e}
\Big].
\end{aligned}
\end{equation}
where $f_s$ and $f_{\mathrm{in}}$ denote the soma and intra-neurite signal fractions, respectively. The Sphere compartment is characterized by the soma diffusivity $D_s$ (which we fixed to $3~\mu\mathrm{m}^2/\mathrm{ms}$ \cite{jallais2024introducing}) and radius $R_s$, while the Stick compartment is described by the intra-neurite axial diffusivity $D_{\mathrm{in}}$. The isotropic Ball compartment is characterized by the extra-cellular diffusivity $D_e$.
To enforce the constraint that the compartment signal fractions sum to one, following \cite{jallais2024introducing} we parameterize the fractions using two latent variables, $k_1$ and $k_2$, uniformly sampled in the interval $[0,1]$. These variables are transformed into valid fractions through:
\begin{equation}
f_{\mathrm{in}}=k_2\sqrt{k_1},
\end{equation}
\begin{equation}
f_s=(1-k_2)\sqrt{k_1},
\end{equation}
\begin{equation}
f_e=1-\sqrt{k_1}.
\end{equation}

\subsection{Dataset}

\subsubsection{Synthetic Data Generation}

Synthetic datasets were generated independently for each biophysical model using the corresponding forward model. For each sample, a parameter vector was randomly drawn from a uniform distribution within the ranges reported in Table S2. The parameter ranges used to generate the synthetic training and test data were selected to span over physiologically plausible values reported in the diffusion-MRI literature, following previously established ranges for the B--B, B--Z, Z--Z \cite{figini2026combined}, Ball-and-Stick \cite{jallais2024introducing}, and SANDI \cite{jallais2024introducing,palombo2020sandi} models.

For the B--B model, the simulated signals consisted of 28 measurements, corresponding to seven b-values acquired at four TE. To match the synthetic representation, the diffusion directions of the in vivo muscle data were averaged for each b-value and TE combination. For the B--Z and Z--Z models, the full directional acquisition was retained, resulting in input vectors of 148 measurements. 

For the Ball-and-Stick and SANDI models, considering all diffusion directions at each b-value, the input vector comprised 266 measurements, matching the in-vivo WAND acquisition protocol.

Synthetic signals were corrupted with Rician noise with effective SNR values uniformly sampled in the range [1,200], following the strategy proposed by Kaandorp et al.~\cite{kaandorp2023deep}. The signal-to-noise ratio was defined as

\[
\mathrm{SNR}=\frac{S_0}{\sigma},
\]

where $S_0$ denotes the noise-free baseline signal acquired at $b=0$ and $\sigma$ is the standard deviation of the Gaussian noise affecting the real and imaginary components. Rician noise was generated by independently adding zero-mean Gaussian noise with standard deviation $\sigma$ to the real and imaginary components of the complex-valued diffusion signal, followed by computation of the signal magnitude.

For each of these models, 200,000 synthetic signals were generated for training, while model performance was evaluated on 40,000 independent test samples generated with a fixed SNR of 25. To assess the effects of the SNR on the performance of the different networks, evaluation was performed on two additional test sets at SNR 10 and SNR 40.

\subsubsection{In Vivo Data}
\label{sec:invivo}
The muscle dataset was acquired from five healthy volunteers (2 males, 3 females; age $32 \pm 6$ years) after written informed consent. The study was approved by the CNR Ethics Committee (Protocol No. 0142383) and conducted in accordance with the Declaration of Helsinki. Prior to MRI acquisition, participants performed repeated tiptoe-standing exercises for up to 10 minutes, or until exhaustion, to induce muscle activation.
 
MRI data were acquired on a 3T Philips Achieva scanner using a combined diffusion--relaxation protocol with four echo times ($\text{TE} = 50, 65, 75, \text{ and } 90 \text{ ms}$) and diffusion weightings of ($b = 15, 30, 50, 100, 300, \text{ and } 600 \text{ s/mm}^2$). For each $b$--TE combination, six diffusion-encoding directions were acquired, together with one $b=0$ image for each echo time, resulting in 148 measurements per voxel. Images were acquired with ($\text{TR} = 1000 \text{ ms}$), slice thickness of 5 mm, in-plane resolution of ($1.2 \times 1.2 \text{ mm}^2$), and a matrix size of ($352 \times 352$). With this dataset, we tested the three diffusion-relaxation models.
 
For the brain experiments, diffusion MRI data from five participants were obtained from the WAND dataset \cite{mcnabb2025wand}. Images were acquired on a 3T Connectome scanner using a single-shot spin-echo echo-planar imaging sequence with $b = \{200, 500, 1200, 2400, 4000, 6000\} \text{ s/mm}^2$ and $\{20, 20, 30, 61, 61, 61\}$ uniformly distributed diffusion directions, together with 13 non-diffusion-weighted images. The acquisition employed an isotropic spatial resolution of 2 mm, $\text{TR} = 3000 \text{ ms}$, $\text{TE} = 59 \text{ ms}$, diffusion gradient duration $\delta = 7 \text{ ms}$, and gradient separation $\Delta = 24 \text{ ms}$. We tested Ball--Stick and SANDI on this dataset.
 
\subsection{Experimental Procedure}

\subsubsection{Neural Network Training and Hyperparameter Optimization}

The different regression approaches (i.e. Point network, MDN and NF) described in the previous sections were implemented using a homogeneous conditioning network based on a standard feedforward neural network architecture commonly adopted for dMRI parameter estimation~\cite{kaandorp2023deep,barbieri2020deep,mastropietro2022supervised}. This design choice allows the effect of the different probabilistic output to be investigated, by comparing deterministic and probabilistic regressors under consistent feature extraction conditions. All models shared a consistent feature extractor composed of fully connected layers, each followed by batch normalization~\cite{ioffe2015batch}, an Exponential Linear Unit (ELU) activation~\cite{clevert2015fast}, and dropout regularization~\cite{srivastava2014dropout}.

The experimental setup was defined in line with previous studies adopting point-estimation approaches \cite{casali2026comprehensive,mastropietro2022supervised,kaandorp2023deep,barbieri2020deep,bertleff2017diffusion}, while an analogous framework was followed for the probabilistic extensions to ensure a fair and consistent comparison across methods. For each biophysical model, the 200,000 simulated signals were randomly divided into training (80\%) and validation (20\%) sets. Hyperparameters were optimized independently for each network using the Optuna framework~\cite{akiba2019optuna}. The optimization employed the Tree-structured Parzen Estimator (TPE), a Bayesian optimization algorithm that iteratively models promising and non-promising regions of the hyperparameter space. Forty optimization trials were performed for each architecture, with each trial trained for a maximum of 300 epochs. Optuna pruning was enabled after the first 100 epochs to stop a trial early if its intermediate validation result is worse than the median of past trials at the same step. The configuration achieving the lowest validation loss was selected for the final model.

For the Point model, the optimized hyperparameters included the number of hidden layers (1--6), hidden layer width (32--512 neurons), dropout probability (0--0.2), and learning rate ($10^{-5}$--$10^{-4}$). For the MDN, the number of Gaussian mixture components was additionally searched in the range (2--20). For the NF, the hyperparameter search also included the number of stacked autoregressive transformations (3--5), the hidden layer dimensions of the MADE networks (two hidden layers of 32, 64, or 128 neurons), and the context embedding dimension (32--128 neurons).

With the selected hyperparameters, the final models were trained via five-fold cross-validation, yielding an ensemble of five networks, each trained from an independent random initialization on a different subset of the data. Adapting the DE approach \cite{lakshminarayanan2017simple}, the predictive distributions of the ensemble members were combined into a uniformly weighted mixture. The resulting distribution reflects the total predictive uncertainty, jointly accounting for aleatoric and epistemic contributions.

Each network was trained for up to 1000 epochs using the Adam optimizer with a batch size of 128 and early stopping based on the validation loss with a patience of 300 epochs. All experiments were performed on an NVIDIA RTX 3070 Ti GPU.

At inference time, 1000 posterior samples were drawn from each ensemble member, yielding a total of 5000 samples for every input signal.

\subsubsection{Bayesian MCMC Fitting}

To provide a comparison with conventional Bayesian approaches for dMRI parameter estimation, posterior distributions were also obtained using MCMC, which is a well-established approach for characterizing the full posterior distributions of microstructural parameters \cite{behrens2003characterization,alexander2008general,alexander2010orientationally, harms2018robust}. MCMC has been previously applied to compare probabilistic neural networks \cite{jallais2024introducing, manzano2025uncertainty}. Given the substantial computational cost of MCMC, its application in this work was limited to the diffusion--relaxation models. 

The MCMC fitting was performed using the implementation available in the Julia \textit{Microstructure.jl} package \cite{gong2026microstructure}. For each signal, 20,000 samples were generated, with the first 15,000 samples discarded as burn-in. The remaining 5,000 samples were retained to approximate the posterior distribution. 

\subsection{Model Evaluation}

To compare the different approaches, we evaluate both parameter estimation performance and uncertainty quality using complementary probabilistic evaluation metrics. These metrics extend beyond conventional accuracy measures by assessing key properties of predictive uncertainty, including posterior calibration and sharpness. These are described in the following sections.

\subsubsection{Accuracy metrics}

The accuracy of parameter estimation was evaluated on the simulated test sets by comparing the posterior median estimates with the ground-truth parameters. The relative median absolute error (MdAE) was used as the primary accuracy metric, which is commonly adopted in literature for supervised fitting tasks \cite{zijlstra2025incorporating,consagra2025deep,mastropietro2022supervised}:

\begin{equation}
\mathrm{MdAE}
=
\mathrm{median}
\left(
\frac{|\boldsymbol{\theta}_{pred}-\boldsymbol{\theta}_{true}|}
{\boldsymbol{\theta}_{true}}
\right).
\end{equation}

To avoid numerical instability for near-zero reference values, a small ($\epsilon = 10^{-6}$) was used as the minimum denominator in the relative MDAE calculation.

Additionally, the agreement between estimated and true parameters was assessed using Spearman's rank correlation coefficient ($\rho$). Scatter plots of predicted versus ground-truth parameters were generated for visual assessment of parameter recovery and systematic deviations.

To investigate how prediction errors on the synthetic test set (SNR 25) vary across the range of ground-truth parameter values, we divided the ground-truth values of each parameter into 10 equally populated bins. For each bin, we computed the median ground-truth value and the MdAE without normalization. These values were plotted for each regression method (Point, MDN, and NF) to assess parameter-dependent variations in prediction accuracy and identify regions of the parameter space associated with larger errors.
\subsubsection{Uncertainty quantification metrics}
The calibration of the predicted posterior distributions was evaluated using the miscalibration area (MISCAL), which summarizes the agreement between empirical and nominal coverage probabilities. To compute this metric, the Prediction Interval Coverage Probability (PICP) was first estimated for a range of nominal coverage levels $\gamma$:

\begin{equation}
\mathrm{PICP}(\gamma)
=
\frac{1}{N}
\sum_{i=1}^{N}
\mathbbm{1}
\left\{
\theta_i \in PI_{\gamma}(x_i)
\right\},
\end{equation}

where $PI_{\gamma}(x_i)$ denotes the $\gamma$-level prediction interval obtained from the posterior distribution for sample $x_i$. The PICP curve was then compared with the ideal calibration line ($\mathrm{PICP}=\gamma$). The miscalibration area (MISCAL) was computed as the area between the two curves. A perfectly calibrated model yields a miscalibration area of zero, with larger values indicating greater deviations from ideal calibration. This scalar summary enables a direct quantitative comparison of calibration performance across models; accordingly, the evaluation of calibration in this work was based exclusively on the miscalibration area. \cite{dai2025uncertainty}.

The sharpness of the posterior distributions was evaluated using the normalized prediction interval width (PINAW) at 90\% confidence, consistent with previous studies that adopt this level for uncertainty quantification and prediction interval assessment \cite{liu2024novel,casali2026comprehensive}.

\begin{equation}
\mathrm{PINAW}_{90}
=
\frac{1}{N R}
\sum_{i=1}^{N}
\left(
U_{90}(x_i)-L_{90}(x_i)
\right),
\end{equation}

where $U_{90}$ and $L_{90}$ are the upper and lower bounds of the 90\% credible interval and $R$ is the range of the corresponding ground-truth parameter. Lower PINAW values indicate narrower and sharper posterior estimates.

Finally, the overall quality of the probabilistic predictions was evaluated using the Continuous Ranked Probability Score (CRPS), which  was computed using its equivalent ensemble representation \cite{gneiting2007strictly},

\begin{equation}
\mathrm{CRPS}
=
\frac{1}{K}
\sum_{k=1}^{K}
\left|
\theta^{(k)}-y
\right|
-
\frac{1}{2K^2}
\sum_{k=1}^{K}
\sum_{l=1}^{K}
\left|
\theta^{(k)}-\theta^{(l)}
\right|,
\end{equation}

where $\{\theta^{(k)}\}_{k=1}^{K}$ are samples drawn from the predicted posterior distribution. This formulation is mathematically equivalent to the integral definition and was used for all reported CRPS values. Lower CRPS values indicate better probabilistic forecasts, as CRPS jointly rewards good calibration and sharpness while penalizing discrepancies between the predictive distribution and the observed outcome.

\subsubsection{
In Vivo Quantitative Assessment} 
To complement the qualitative assessment of the in-vivo data, we performed a quantitative comparison of the fitted diffusion models. Since a ground truth of the parameters is not available in vivo, for each subject and method the goodness of fit was assessed using the root-mean-square error (RMSE) between the measured diffusion-weighted signals and the corresponding model-predicted signals across the acquired b-values and echo times.

Additionally, for each parameter method-wise median values were compared using Bland–Altman analysis, reporting the mean bias between methods and the corresponding 95\% limits of agreement (LoA). In addition, Lin's concordance correlation coefficient (CCC) was calculated to quantify agreement between methods, incorporating both precision and deviation from the line of identity. These analyses were performed separately for the brain and muscle datasets and were intended to quantify NF and MDN agreement and model fit in vivo.

\subsection{Statistical Analysis}
Prediction errors were compared across methods using paired non-parametric tests, with the same synthetic voxels evaluated for each method. For each model, SNR, and parameter, an overall comparison was performed using the Friedman test, with Kendall’s W reported as a measure of effect size \cite{fiel2026effect}. When significant, pairwise differences between Point, MDN, and NF were assessed using Wilcoxon signed-rank tests, with Holm correction applied to the three pairwise comparisons.

\section{Results}

The hyperparameters chosen by the Optuna trials were summarized in Table S3, S4 and S5 for Point, MDN and NF, respectively. Regarding computational cost, the total training time, including hyperparameter tuning and final model training, was 47 h for Point-DNN, 71 h for MDN, and 283 h for NF. The computational efficiency of posterior inference was evaluated by measuring the time required to generate 5,000 posterior samples for each method. The average inference times were approximately 1.5 ms per voxel for MDN, 8.8 ms per voxel for NF, and 308 ms per voxel for MCMC. Differences in computational times among different biophysical models were negligible.

\subsection{Diffusion-Relaxation Models}

\subsubsection{Accuracy}

\begin{figure*}[!t]
\centerline{\includegraphics[width=0.85\textwidth]{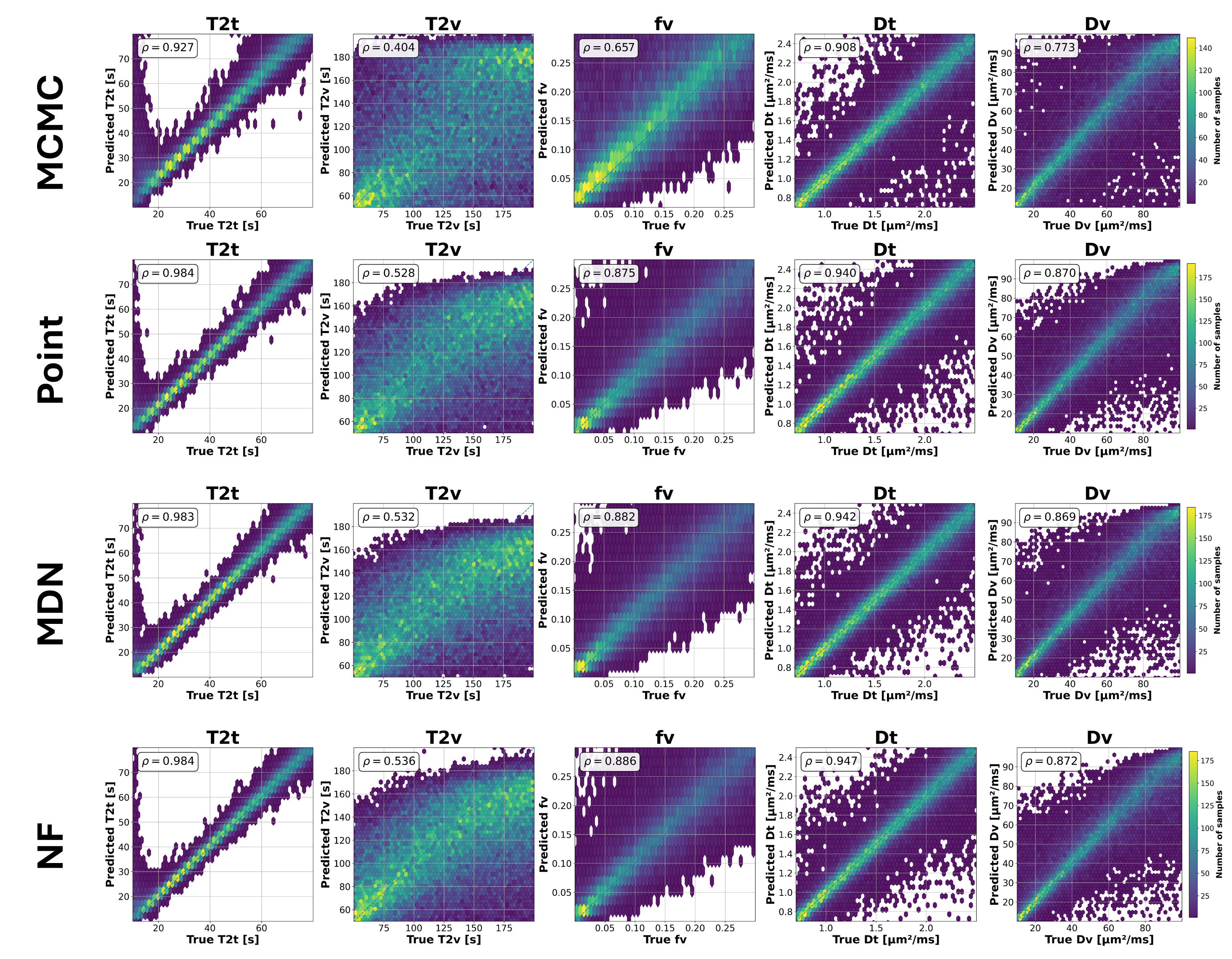}}
\caption{Scatter Plot evaluated on the test set at SNR 25 for the B-B biophysical model. Spearman's rho is indicated on the top-left part of the figure.}
\label{fig:scatter}
\end{figure*}

Table~\ref{tab:mdae} reports the MdAE values for all estimated parameters across the different biophysical muscle models and inference methods (MCMC, Point, MDN, and NF). The quantitative results are complemented by the scatter plots shown in Figure~\ref{fig:scatter} for the B-B model and Figures S1 and S2 for the B-Z and Z-Z models. As observed from the scatter plots, the neural network-based approaches (MDN and NF) exhibited comparable fitting performance, whereas MCMC consistently produces the least accurate predictions. Among the estimated parameters, $T2_{t}$ and $D_{t}$ showed the highest identifiability and are accurately recovered across all methods, followed by $f_{v}$ and $D_{v}$. In contrast, $T2_{v}$ represented the most challenging parameter to estimate, particularly at the upper end of the tested range, where the differences between signal curves corresponding to different $T2_{v}$ values become less pronounced.

Across all acquisition settings, the DNNs methods consistently outperformed MCMC for all parameters. The differences between MDN and NF were generally small, with comparable performance observed for $T2_{v}$, $D_{t}$, and $D_{v}$.

For the anisotropic models (B-Z and Z-Z), MDN generally achieved lower MdAE values for the directional components, with the improvement being more evident in the B-Z model (16.0 \%, 15.7 \%, 8.6 \% vs 18.8 \%, 18.9 \%, 9.2 \% for $x$, $y$, and $z$, respectively) and less pronounced in the Z-Z model.

The evaluation of the trend in MdAE and its dispersion, represented by the interquartile range (IQR), across different SNR levels is provided in Figure~S3. The results show how prediction accuracy and variability decrease, as expected, with increasing noise level across all the evaluated models and parameters. The statistical analysis identified significant differences between methods for most parameter comparisons. Given the large number of synthetic voxels, Kendall’s W was additionally evaluated as an effect-size measure for the Friedman test. Kendall’s W was below 0.1 \cite{fiel2026effect} for all model, SNR, and parameter configurations, indicating that the overall effect of the inference method on prediction error was small despite the statistical significance observed in several comparisons.

The prediction error as a function of the ground-truth parameter values for the diffusion--relaxation models, evaluated on synthetic data at SNR = 25, is shown in Figure S4 for all parameters.

\begin{table*}[t]
\label{tab:mdae}
\centering
\caption{MdAE (\%) comparison across different diffusion--relaxation biophysical models and networks evaluated on the test set at SNR 25. Lower is better ($\downarrow$).}
\label{tab:mdae}
\begin{tabular}{llcccccccccc}
\toprule
Biophysical & Network & $T2_t$ & $T2_v$ & $f_v$ & $D_t$ & $D_v$ & $D_{\perp t}$ & x & y & z & $D_{\perp v}$ \\
\midrule

\multirow{4}{*}{B-B}
& MCMC & 8.5 & 28.7 & 31.9 & 5.1 & 12.0 & / & / & / & / & / \\
& Point & 3.9 & 20.8 & 18.3 & 4.4 & 9.3 & / & / & / & / & / \\
& MDN   & 3.6 & 20.8 & 18.8 & \textbf{4.3} & 9.3 & / & / & / & / & / \\
& NF    & \textbf{3.0} & \textbf{20.7} & \textbf{18.0} & \textbf{4.3} & \textbf{9.3} & / & / & / & / & / \\
\midrule

\multirow{4}{*}{B-Z}
& MCMC & 5.7 & 29.4 & 31.1 & 9.0 & 12.5 & 14.1 & 31.1 & 63.0 & 20.6 & / \\
& Point & 3.3 & 20.5 & 18.9 & 6.6 & 8.9 & 10.3 & 16.2 & 16.4 & \textbf{8.6} & / \\
& MDN   & 3.2 & 20.3 & 18.3 & 6.6 & 8.9 & 10.1 & \textbf{16.0} & \textbf{15.7} & \textbf{8.6} & / \\
& NF    & \textbf{3.1} & \textbf{20.1} & \textbf{17.5} & \textbf{6.4} & \textbf{8.9} & \textbf{10.0} & 18.8 & 18.9 & 9.2 & / \\
\midrule

\multirow{4}{*}{Z-Z}
& MCMC & 7.0 & 29.1 & 51.3 & 11.2 & 18.1 & 15.7 & 19.8 & 60.1 & 14.5 & 18.0 \\
& Point & 5.0 & 20.5 & 18.2 & 8.6 & 12.1 & 11.7 & 14.5 & 14.3 & 6.8 & 13.3 \\
& MDN   & 4.0 & 20.3 & 17.5 & 8.3 & 11.9 & 11.6 & 13.7 & \textbf{13.5} & \textbf{5.3} & 13.1 \\
& NF    & \textbf{3.8} & \textbf{20.2} & \textbf{17.0} & \textbf{8.0} & \textbf{11.8} & \textbf{11.5} & \textbf{13.6} & \textbf{13.5} & 6.0 & \textbf{13.0} \\
\bottomrule
\end{tabular}
\end{table*}

\subsubsection{Uncertainty Quantification}

The UQ metrics are reported in Table~\ref{tab:miscal} (miscalibration area) and Table~\ref{tab:crps} (CRPS), while the PINAW values are provided in Table S6.  

MCMC exhibited substantially higher miscalibration compared with the DNN-based approaches across all biophysical models. In contrast, the DNN approaches achieved considerably better calibration. Between MDN and NF, the calibration performance was generally comparable across most parameters and achieving low miscalibration (below 6.1\%). MDN showed slightly higher miscalibration than NF for  $T2_{t}$  (6.1\% vs 1.4\%, 5.4\% vs 1.1\% and 5.6 \% vs 3.7 \%, respectively) across all biophysical models. However, MDN achieved slightly better calibration for the directional parameters in the anisotropic models. The CRPS results confirmed the overall similarity between MDN and NF, with only negligible differences observed across most parameters.

\begin{figure*}[!t]
\centerline{\includegraphics[width=0.8\textwidth]{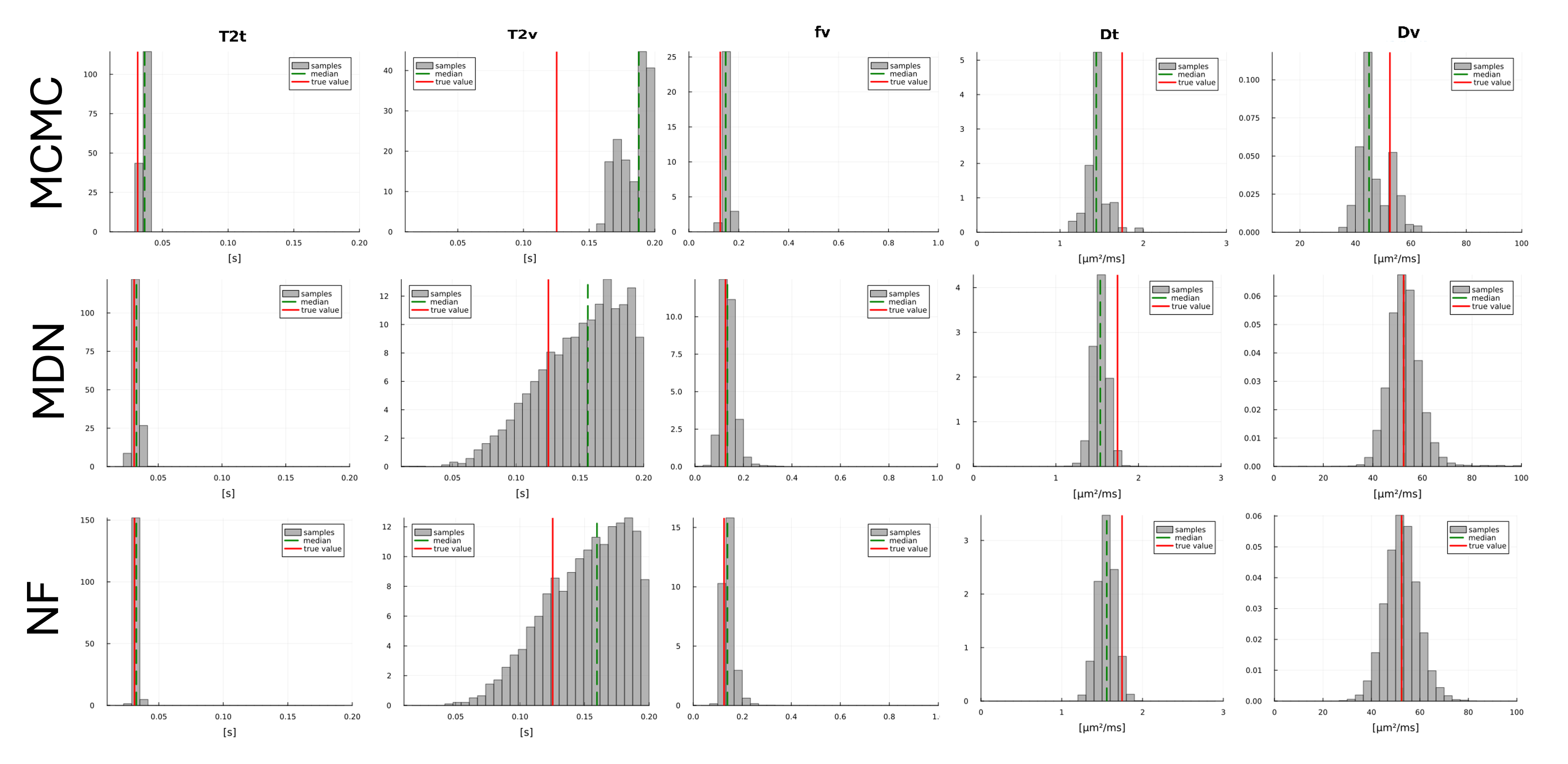}}
\caption{Posterior distribution obtained using MCMC, MDN and NF for the B-B models using a voxel from the test set at SNR 25.}
\label{fig:posterior}
\end{figure*}

The PINAW analysis (Table S6) further highlights the parameters associated with higher predictive uncertainty (i.e. less sharpness). In particular,  $T2_{v}$  and  $f_{v}$  consistently exhibited larger prediction intervals, reflecting their lower identifiability and the increased uncertainty in their estimation compared with the other model parameters. The quantitative similarity between NF and MDN is further illustrated by the posterior distributions shown in Figure~\ref{fig:posterior} for an example voxel, which exhibit highly similar shapes across the two probabilistic DNNs.

\begin{table*}[t]
\label{tab:miscal}
\centering
\caption{MISCAL (\%) comparison across different diffusion--relaxation biophysical models and networks evaluated on the test set and SNR 25. Lower is better ($\downarrow$).}
\label{tab:miscal}
\begin{tabular}{llcccccccccc}
\toprule
Biophysical & Network & $T2_t$ & $T2_v$ & $f_v$ & $D_t$ & $D_v$ & $D_{\perp t}$ & x & y & z & $D_{\perp v}$ \\
\midrule

\multirow{3}{*}{B-B}
& MCMC & 32.3 & 28.4 & 27.1 & 3.3 & 16.7 & / & / & / & / & / \\
& MDN  & 6.1  & \textbf{0.2} & 2.9  & 2.4 & 2.1  & / & / & / & / & / \\
& NF   & \textbf{1.4} & 0.3 & \textbf{0.4} & \textbf{0.1} & \textbf{1.8} & / & / & / & / & / \\
\midrule

\multirow{3}{*}{B-Z}
& MCMC & 29.7 & 35.3 & 33.5 & 19.8 & 28.4 & 24.5 & 23.1 & 34.1 & 27.8 & / \\
& MDN  & 5.4  & \textbf{1.0} & 0.7 & \textbf{0.6} & \textbf{3.0} & 3.2 & \textbf{0.3} & \textbf{0.2} & \textbf{0.7} & / \\
& NF   & \textbf{1.1} & 1.4 & \textbf{0.6} & 0.8 & 3.5 & \textbf{1.4} & 1.4 & 1.3 & 1.1 & / \\
\midrule

\multirow{3}{*}{Z-Z}
& MCMC & 30.8 & 35.4 & 39.4 & 22.5 & 32.8 & 26.8 & 21.8 & 37.0 & 29.8 & 30.4 \\
& MDN  & 5.6 & \textbf{0.8} & 2.8 & 1.1 & \textbf{0.8} & \textbf{3.0} & \textbf{1.2} & \textbf{1.3} & 1.7 & \textbf{0.8} \\
& NF   & \textbf{3.7} & 1.0 & \textbf{1.4} & \textbf{0.4} & \textbf{0.8} & 4.5 & 2.4 & 2.8 & \textbf{0.9} & 4.0 \\
\bottomrule
\end{tabular}
\end{table*}

\begin{table*}[t]
\centering
\label{tab:crps}
\scriptsize
\setlength{\tabcolsep}{1.5pt}
\caption{Comparison of CRPS across different diffusion--relaxation biophysical models and networks evaluated on the test set and SNR 25 (median $\pm$ median absolute deviation). Lower is better ($\downarrow$).}
\label{tab:crps}
\begin{tabular}{llcccccccccc}
\toprule
Setting & Model &
$T2_t$ & $T2_v$ & $f_v$ & $D_t$ & $D_v$ & $D_{\perp t}$ & x & y & z & $D_{\perp v}$ \\
&
&
(ms) & (ms) & (\%) &
($10^{-2}\mu$m$^2$/ms) &
($\mu$m$^2$/ms) &
(\%) & (\%) & (\%) & (\%) & (\%)\\
\midrule

\multirow{3}{*}{B-B}
& MCMC & $2.6\pm1.4$ & $24.2\pm16.8$ & $3.0\pm2.2$ &
$5.6\pm3.1$ & $4.1\pm2.6$ & / & / & / & / & / \\
& MDN  & $1.0\pm0.4$ & $16.4\pm6.9$ & $1.7\pm0.8$ &
$4.5\pm2.3$ & $\mathbf{3.3\pm2.1}$ & / & / & / & / & / \\
& NF   & $\mathbf{0.8\pm0.4}$ & $\mathbf{16.2\pm7.0}$ & $\mathbf{1.6\pm0.9}$ &
$\mathbf{4.5\pm2.4}$ & $3.4\pm2.1$ & / & / & / & / & / \\
\midrule

\multirow{3}{*}{B-Z}
& MCMC & $1.7\pm1.0$ & $27.8\pm20.0$ & $3.2\pm2.3$ &
$9.9\pm6.2$ & $4.6\pm3.3$ &
$5.0\pm3.4$ & $6.1\pm4.4$ & $14.1\pm10.8$ & $8.9\pm7.3$ & / \\
& MDN  & $\mathbf{0.9\pm0.3}$ & $16.1\pm7.1$ & $1.6\pm0.8$ &
$6.6\pm3.4$ & $3.2\pm2.1$ &
$3.4\pm1.9$ & $\mathbf{4.1\pm2.5}$ & $\mathbf{4.1\pm2.5}$ & $\mathbf{3.2\pm2.2}$ & / \\
& NF   & $0.9\pm0.4$ & $\mathbf{15.8\pm7.0}$ & $\mathbf{1.5\pm0.8}$ &
$\mathbf{6.4\pm3.3}$ & $\mathbf{3.2\pm2.0}$ &
$\mathbf{3.4\pm1.8}$ & $4.2\pm2.6$ & $4.2\pm2.6$ & $3.6\pm2.4$ & / \\
\midrule

\multirow{3}{*}{Z-Z}
& MCMC & $2.2\pm1.4$ & $27.4\pm19.5$ & $5.7\pm4.1$ &
$12.3\pm7.8$ & $6.8\pm5.1$ &
$5.7\pm3.8$ & $4.2\pm2.8$ & $11.5\pm8.9$ & $6.4\pm5.2$ & $7.1\pm5.4$ \\
& MDN  & $1.2\pm0.5$ & $16.3\pm7.1$ & $\mathbf{1.5\pm0.7}$ &
$8.8\pm4.6$ & $\mathbf{4.4\pm2.6}$ &
$\mathbf{4.0\pm2.1}$ & $3.9\pm2.1$ & $\mathbf{2.9\pm1.5}$ & $2.8\pm1.5$ & $\mathbf{4.8\pm2.8}$ \\
& NF   & $\mathbf{1.1\pm0.6}$ & $\mathbf{15.8\pm7.1}$ & $1.5\pm0.8$ &
$\mathbf{8.5\pm4.4}$ & $4.4\pm2.6$ &
$3.9\pm2.1$ & $\mathbf{3.1\pm1.8}$ & $3.1\pm1.8$ & $\mathbf{2.7\pm1.7}$ & $4.7\pm2.7$ \\
\bottomrule
\end{tabular}
\end{table*}

\subsubsection{In Vivo}
\begin{figure*}[!t]
\centerline{\includegraphics[width=0.8\textwidth]{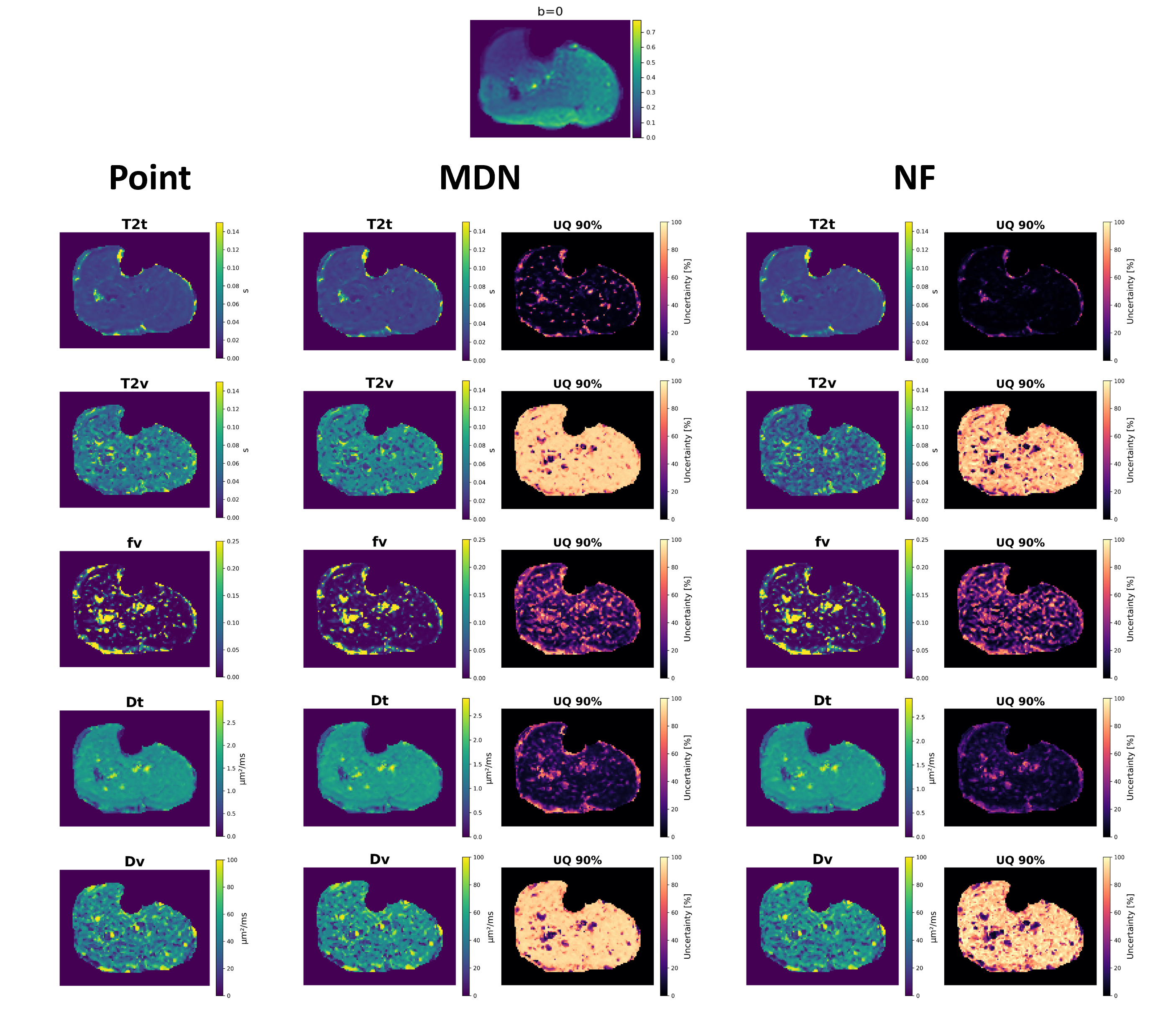}}
\caption{ In vivo muscle data fitted using Point, MDN and NF for the B–B model, alongside the b0 image. Uncertainty maps are shown as 90\% confidence intervals derived from the predicted posterior distributions calculating the quantiles. To enable comparison across parameters, uncertainty intervals were normalized by the corresponding prior ranges used in the simulations}
\label{fig:invivo}
\end{figure*}

Figure~\ref{fig:invivo} presents in vivo leg muscle parameter predictions using the B–B model obtained with the Point estimate and the probabilistic DNNs, together with the corresponding uncertainty maps normalized by the prior ranges used in the simulations. As expected, the uncertainty maps highlight higher uncertainty for $D_{v}$ and $T2_{v}$, which are the parameters most sensitive to noise. Consistent with the simulated results, the predicted parameter maps and associated uncertainties were largely comparable across the DNNs, with the exception of $T2_{t}$, for which the MDN exhibited slightly higher uncertainty. The maps were also consistent with the lower uncertainty associated with $T2_{t}$ and $D_{t}$, as expected from their higher identifiability, while $f_{v}$ showed an intermediate level of uncertainty. The estimated posterior median values were highly consistent across the probabilistic DNNs and the Point model.

The predictions on the B-Z and Z-Z anisotropic models are shown in Supplementary Materials Figure S7 and Figure S8. For these models, mean diffusivity (MD) and fractional anisotropy (FA) maps were computed from the estimated parallel and perpendicular diffusivities.

The qualitative evaluation was complemented by Bland–Altman analysis (Figure S9) and RMSE assessment (Figure S10) between the real and reconstructed signals. Overall, the Bland–Altman analysis showed good concordance, except for more challenging parameters such as T2v, which exhibited lower CCC values, larger biases, and wider LoA. Median RMSE values were generally in the range of 3–5\%, with slightly lower (i.e., better) RMSE values for NF, followed by MDN, while Point estimates showed the highest RMSE.
 
\subsection{Ball--Stick and SANDI Models}

Given the results obtained for the diffusion-relaxation models, where MCMC showed consistently lower accuracy and worse probabilistic performance compared with the DNNs, the following experiments focus on the comparison between the probabilistic DNN-based methods. 

\subsubsection{Accuracy}

\begin{figure}[!t]
\centerline{\includegraphics[width=0.5\textwidth]{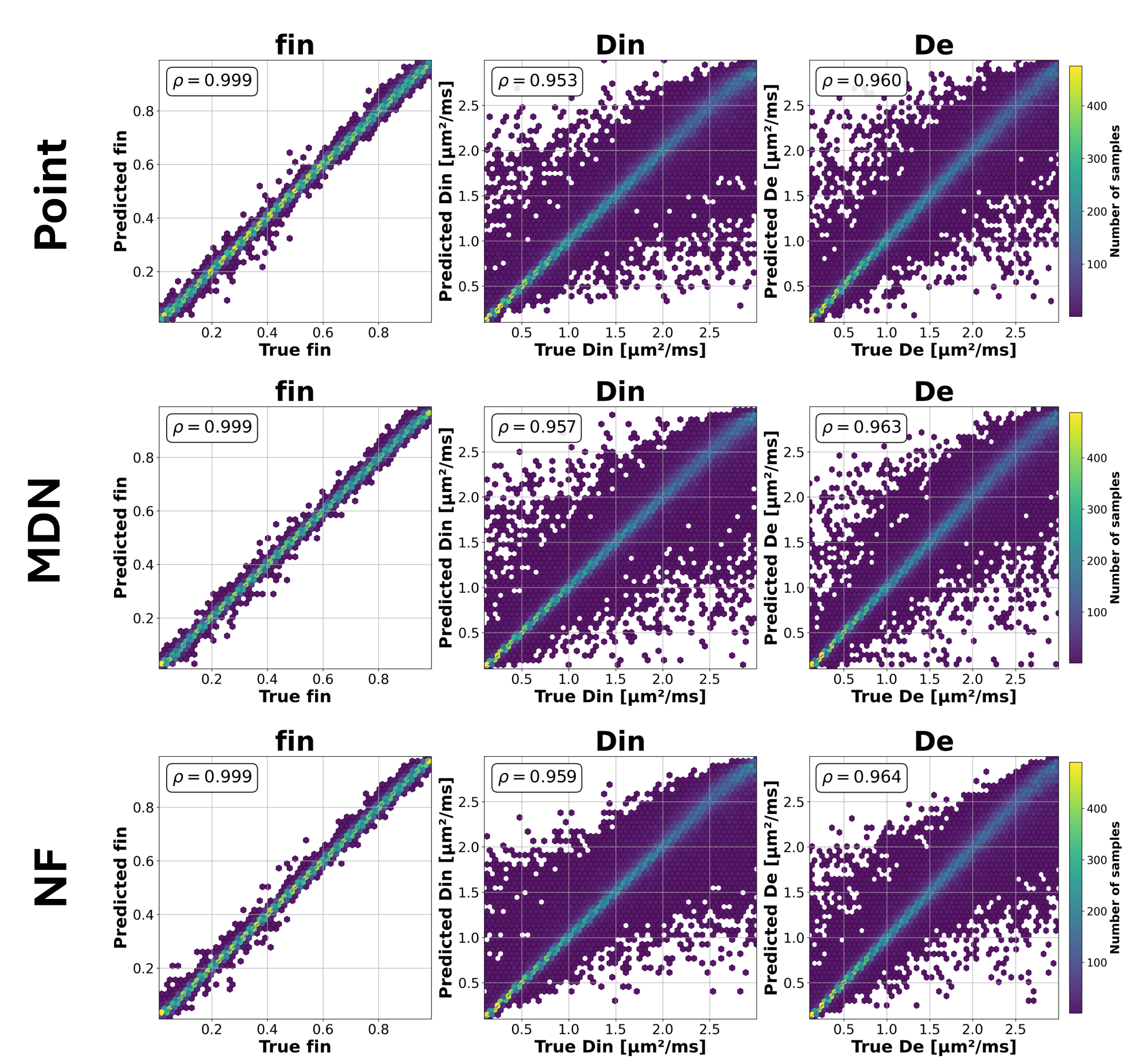}}
\caption{Scatter Plot evaluated on the test set at SNR 25 for the Ball-Stick biophysical model. Spearman’s rho is indicated on
the top-left part of the figure}
\label{fig:scatter_bs}
\end{figure}

Table~\ref{tab:brain_metrics} reports the MdAE values for all estimated parameters across the Ball--Stick and SANDI models for the different DNN architectures. These results are complemented by the scatter plots shown in Figure~\ref{fig:scatter_bs} for the Ball--Stick model and Figure~S11 for the SANDI model.

For the Ball--Stick model, the performance was comparable across all networks, with all approaches achieving excellent parameter estimation accuracy. This is demonstrated by the low MdAE values (below 4\% for all parameters) and the tight agreement observed in the scatter plots.

In contrast, results for the SANDI model were more heterogeneous, with larger errors observed for several parameters. In particular, $D_{\mathrm{in}}$ and $f_s$ showed MdAE values of approximately 26-28\%, indicating limited identifiability. The NF achieved lower errors for $f_{\mathrm{in}}$ (8.7\%) compared with the other networks; however, it resulted in higher errors for $D_{\mathrm{in}}$, $f_s$, and $R_s$. As shown in Figure~S11, $D_{\mathrm{in}}$ exhibited the lowest identifiability among the estimated parameters, with all networks showing a tendency to predict values concentrated around the prior distribution range.

Similarly to the evaluation described for the diffusion--relaxation models, the trend in MdAE and IQR across different SNR levels is provided in Figure~S12. Even in this configuration, the statistical analysis identified significant differences between methods for most parameter comparisons. Similarly, Kendall’s W was below 0.1 \cite{fiel2026effect} for all model, SNR, and parameter configurations, with the exception of $D_{in}$ at SNR 10 (W=0.22).

The prediction error as a function of the ground-truth parameter values for the Ball-Stick and SANDI models, evaluated on synthetic data at SNR = 25, is shown in Figure S13 for all parameters.

\subsubsection{Uncertainty Quantification}
The UQ metrics (MISCAL and CRPS) are reported in Table~\ref{tab:brain_metrics},while the PINAW values are provided in Table S7. The Ball--Stick and SANDI models demonstrated worse calibration performance compared with the diffusion--relaxation models, with NF showing slightly better calibration for the parameters of the Ball-Stick model (i.e., 7.8\% vs 5.1\%, 1.4\% vs 1.0\% for $f_{in}$ and $D_{in}$, respectively). For SANDI, miscalibration errors were generally mixed. For $D_{in}$, NF MISCAL was 8.2\% compared with 10.0\% for MDN, 6.6\% vs 9.8\% and 7.5\% vs 7.6 for \%$f_{s}$ and \%$R_{s}$, respectively. MDN instead showed better calibration for $f_{in}$ and $D_{e}$ (5.0\% vs 7.2\% and 9.7\% vs 10.9\%, respectively).

Table~\ref{tab:brain_metrics} reflected the comparable predictive uncertainty between the two probabilistic models for Ball-Stick. This also was the case with SANDI, with the largest difference observed for $f_{in}$ (5.6 vs 2.6 \%  in MDN vs NF, respectively.). 

\begin{figure}[!t]
\centerline{\includegraphics[width=0.55\textwidth]{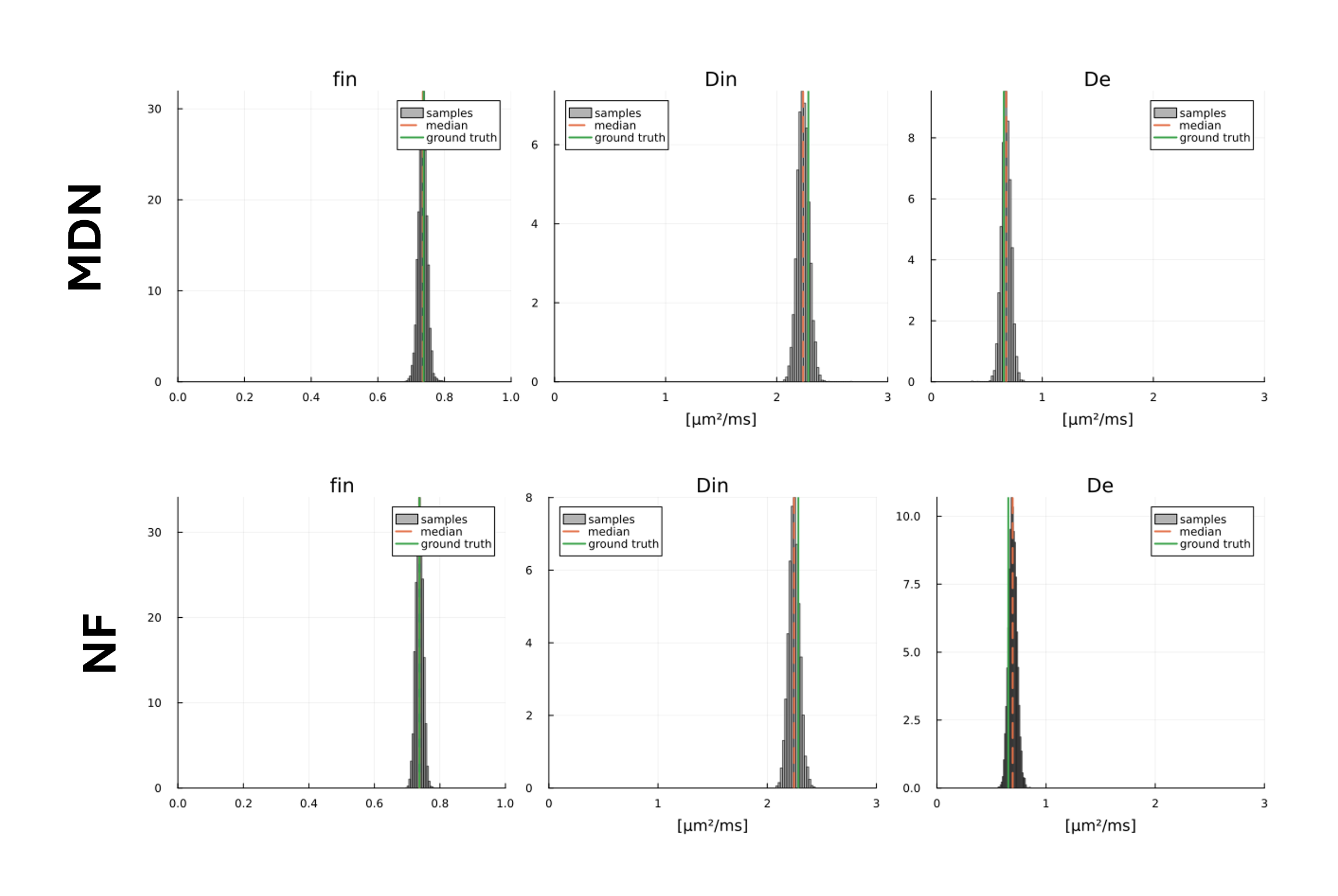}}
\caption{Posterior distribution obtained using MDN and NF for the Ball-Stick models using a voxel from the test set
at SNR 25.}
\label{fig:posterior_bs}
\end{figure}

The PINAW values reported in Table S6 demonstrated sharper posteriors in the Ball-Stick models (also visible in Figure~\ref{fig:posterior_bs}), indicating higher confidence in the predicted parameters.

In contrast, the SANDI model exhibited higher uncertainty (i.e., higher PINAW), particularly for the difficult-to-identify parameter $D_{in}$, where the 90\% PINAW was around 85\% for both DNNs. The increased difficulties of identifiability in SANDI parameter estimation were also reflected by the multimodal posteriors shown in Figure S14, especially for $D_{in}$ and $f_{s}$.

\begin{table*}[t]
\centering
\scriptsize
\setlength{\tabcolsep}{2pt}

\caption{Comparison of reconstruction accuracy (MdAE), calibration (MISCAL) and overall quality (CRPS) across different Ball--Stick and SANDI biophysical models and networks evaluated on the test set at SNR 25. Lower is better ($\downarrow$). CRPS values are reported as median $\pm$ median absolute deviation.}
\label{tab:brain_metrics}

\begin{tabular}{llccccc}
\toprule

\multicolumn{7}{c}{\textbf{MdAE (\%)}}\\
\midrule

Biophysical & Network & 
$f_{\mathrm{in}}$ & $D_e$ & $D_{\mathrm{in}}$ & $f_s$ & $R_s$ \\

\midrule

\multirow{3}{*}{Ball--Stick}
& Point & 1.8 & 4.1 & 3.9 & / & / \\
& MDN   & 1.6 & 3.8 & 3.4 & / & / \\
& NF    & \textbf{1.5} & 3.8 & \textbf{3.2} & / & / \\

\midrule

\multirow{3}{*}{SANDI}
& Point & 12.7 & 7.8 & \textbf{26.2} & \textbf{26.4} & 10.8 \\
& MDN   & 12.5 & \textbf{7.4} & 26.5 & 27.6 & \textbf{10.6} \\
& NF    & \textbf{8.7} & 7.6 & 28.4 & 28.5 & 11.4 \\

% ------------------------------------------------

\midrule
\multicolumn{7}{c}{}\\[-2mm]
\multicolumn{7}{c}{\textbf{MISCAL (\%)}}\\
\midrule

Biophysical & Network & 
$f_{\mathrm{in}}$ & $D_e$ & $D_{\mathrm{in}}$ & $f_s$ & $R_s$ \\

\midrule

\multirow{2}{*}{Ball--Stick}
& MDN & 7.8 & 1.0 & 1.4 & / & / \\
& NF  & \textbf{5.1} & 1.0 & \textbf{1.0} & / & / \\

\midrule

\multirow{2}{*}{SANDI}
& MDN & \textbf{5.0} & \textbf{9.7} & 10.0 & 9.8 & 7.6 \\
& NF  & 7.2 & 10.9 & \textbf{8.2} & \textbf{6.6} & \textbf{7.5} \\

% ------------------------------------------------

\midrule
\multicolumn{7}{c}{}\\[-2mm]
\multicolumn{7}{c}{\textbf{CRPS}}\\
\midrule

Biophysical & Network & 
$f_{\mathrm{in}}$ (\%) &
$D_e$ ($10^{-2}$ $\mu$m$^2$/ms) &
$D_{\mathrm{in}}$ ($10^{-2}$ $\mu$m$^2$/ms) &
$f_s$ (\%) &
$R_s$ ($\mu$m) \\

\midrule

\multirow{2}{*}{Ball--Stick}
& MDN &
0.5 $\pm$ 0.2 &
\textbf{3.7 $\pm$ 2.5} &
3.3 $\pm$ 2.2 &
/ & / \\

& NF &
0.5 $\pm$ 0.2 &
3.8 $\pm$ 2.6 &
\textbf{3.2 $\pm$ 2.2} &
/ & / \\

\midrule

\multirow{2}{*}{SANDI}
& MDN &
3.4 $\pm$ 1.9 &
13.3 $\pm$ 8.7 &
35.0 $\pm$ 10.0 &
\textbf{5.6 $\pm$ 3.7} &
0.7 $\pm$ 0.5 \\

& NF &
\textbf{2.6 $\pm$ 2.0} &
13.3 $\pm$ 8.7 &
\textbf{34.2 $\pm$ 16.3} &
5.8 $\pm$ 3.6 &
0.7 $\pm$ 0.5 \\

\bottomrule
\label{tab:brain_metrics}
\end{tabular}

\end{table*}
\subsubsection{In Vivo}

\begin{figure*}[!t]
\centerline{\includegraphics[width=0.9\textwidth]{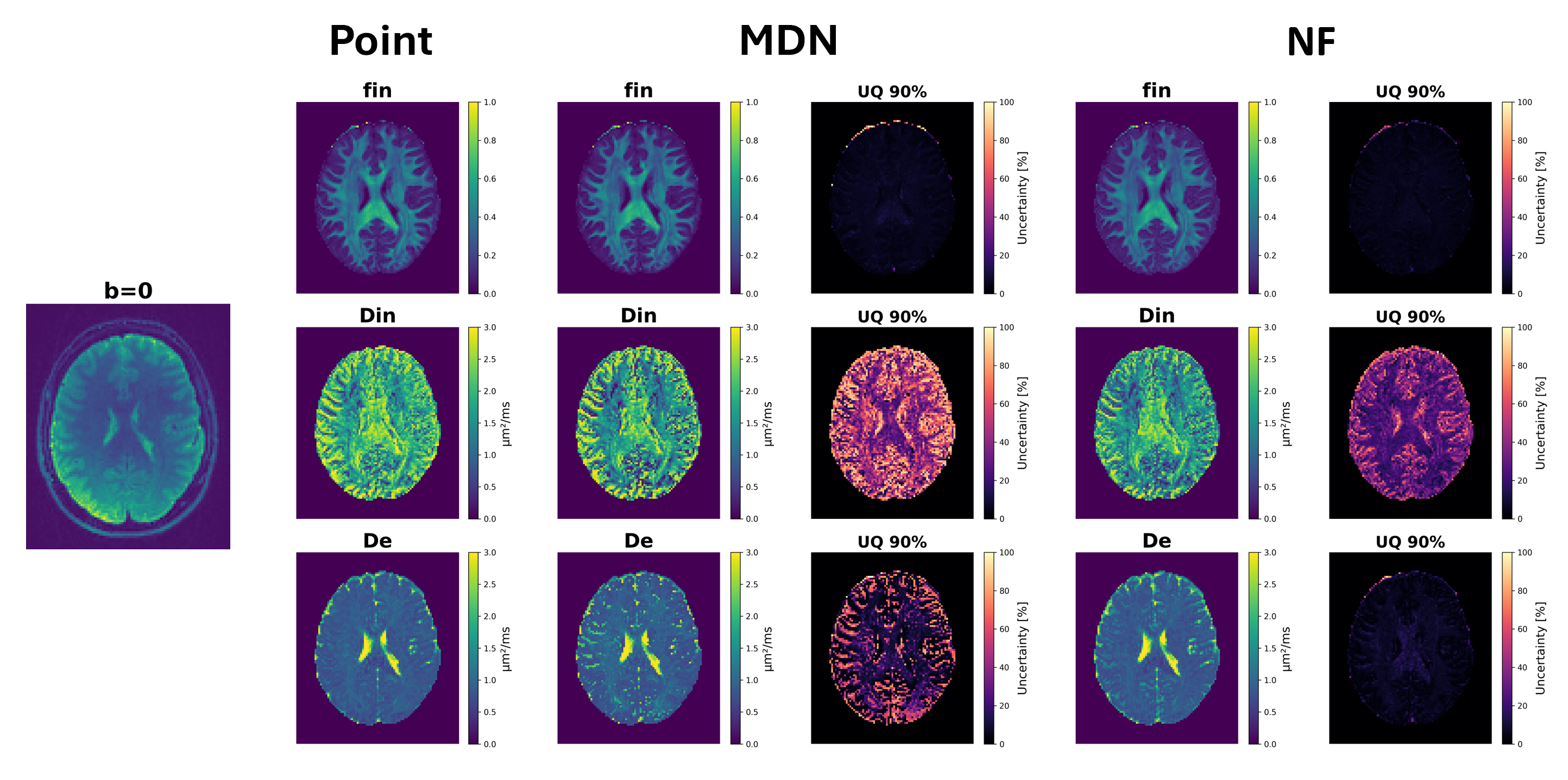}}
\caption{In vivo brain fitted using Point, MDN and NF for the Ball--Stick model, alongside the b0 image. Uncertainty maps are shown as 90\% confidence intervals derived from the predicted posterior distributions calculating the quantiles. Uncertainty intervals were normalized by the corresponding prior ranges used in the simulations.}
\label{fig:invivo_bs}
\end{figure*}

The evaluation on in vivo data is reported in Figure~\ref{fig:invivo_bs} for the Ball--Stick model, while the corresponding SANDI parameter maps are shown in Figure~S15. For the Ball--Stick model, the estimated maps were largely consistent across the different probabilistic networks for $D_e$ and $f_{in}$. In the uncertainty maps, $f_{in}$ was the parameter estimated with the highest confidence by both networks, whereas $D_{in}$ was associated with greater uncertainty. The estimation of $D_e$ was more confident for NF than for MDN.

For the SANDI model, the estimated parameter contrasts were generally consistent across the different networks. The largest differences were observed for parameters that were also more challenging to estimate in the simulation experiments, as indicated by their higher MdAE values. The uncertainty maps further supported this trend, showing higher uncertainty overall, consistent with the increased complexity of the model. In particular, parameters with lower identifiability, such as $D_{in}$ and $R_s$, exhibited greater uncertainty. Differences in uncertainty between the two networks were also more pronounced than in the Ball-Stick model, most notably for $f_{in}$, for which MDN showed greater uncertainty than NF.

The Bland–Altman analysis (Figure S16) showed good agreement between MDN and NF for the Ball-and-Stick model, whereas greater divergence was observed for the SANDI model, particularly for $f_{in}$ and $D_{e,in}$, with CCC values of 0.15 and 0.30, respectively. The RMSE analysis (Figure S17) showed comparable median values across the networks for the Ball-and-Stick model, although MDN exhibited greater dispersion. In SANDI, MDN achieved lower RMSE values than both Point and NF.

\section{Discussion}
 
Through this work, we aim to contribute to the further adoption of probabilistic DNNs for dMRI parameter estimation by providing an evaluation of their capabilities across different biophysical models and neural density estimators. To this aim, we performed a comprehensive investigation of the main probabilistic DNNs approaches for dMRI parameter estimation (i.e. MDN and NF). Building on previous work \cite{casali2026comprehensive}, the evaluation went beyond conventional point-estimation metrics by assessing the quality of the predicted uncertainty. Specifically, calibration, sharpness, and overall probabilistic performance were evaluated using the miscalibration area, PINAW, and CRPS, respectively.

To ensure a fair comparison between architectures, we performed an extensive hyperparameter optimization procedure. Unlike previous studies that commonly relied on predefined configurations without systematic tuning \cite{jallais2024introducing,manzano2025uncertainty,consagra2025deep,casali2026comprehensive,zhang2019implicit,barbieri2020deep}, we employed the Optuna framework \cite{akiba2019optuna} to optimize the architecture and training parameters of each probabilistic model. For NFs, additional architecture-specific parameters were optimized, including the number of flow transformations, the number of neurons in MADE blocks, and the dimensionality of the context embedding. This procedure extends the original $\mu$GUIDE \cite{jallais2024introducing} framework by identifying optimized configurations for dMRI parameter estimation. The complete hyperparameter search and final training procedure required approximately 2000 hours of computational time across the five investigated biophysical models.

The investigated biophysical models were selected to span a broad range of multicompartmental representations. This diversity enabled the assessment of probabilistic DNNs under different levels of model complexity and parameter identifiability, providing a more general evaluation compared with previous studies focusing on a single tissue or model.

\subsection{Diffusion--Relaxation Models}

For diffusion--relaxation models, the different probabilistic DNNs showed highly consistent performance, with comparable accuracy and uncertainty estimates. Small differences were observed for anisotropic Zeppelin-based models, where MDNs provided slightly improved estimation of orientation-related parameters. Consistent observations were obtained in the in vivo experiments, where parameter maps generated by the different probabilistic networks exhibited highly similar spatial contrasts.The Bland-Altman plots (Figure S9) revealed good agreement between MDN and NF median predictions. Similarly, the RMSE values (Figure S10) were comparable between the two models, with NF achieving a slightly lower RMSE.

These results suggest that, for the investigated diffusion--relaxation models, the choice of posterior density estimator has a limited impact on the resulting parameter estimates and uncertainty characterization. 

The MCMC experiments yielded less accurate and more biased parameter estimates, together with lower calibration performance, compared with the probabilistic DNN approaches. Similar observations have been reported in previous work, where probabilistic DNNs provided less biased estimates of microstructural parameters compared with conventional fitting approaches \cite{jallais2024introducing}. These results should nevertheless be interpreted in light of the practical challenges associated with MCMC sampling in complex multicompartment dMRI models. In particular, efficient exploration of highly degenerate or multimodal posteriors can require careful, model-specific tuning of the sampling procedure \cite{harms2018robust}. Therefore, the posterior samples obtained with MCMC in this study should be regarded as a practical Bayesian reference rather than a definitive ground truth, as incomplete convergence or insufficient exploration of the posterior may affect the resulting estimates. The MCMC implementation used here, provided by Microstructure.jl, is based on the Metropolis--Hastings algorithm \cite{gong2026microstructure}; comparisons with alternative sampling strategies, including more advanced MCMC algorithms, represent a direction for future work.

\subsection{Ball--Stick and SANDI}

The Ball--Stick and SANDI models showed more heterogeneous behavior. In particular, the Ball--Stick model, despite achieving excellent fitting performance with low MdAE values (below 4\% for all parameters), exhibited some degree of miscalibration, especially for MDN (up to 7.8\% compared with 5.1\% for NF in $f_{in}$). The combination of relatively high miscalibration and sharp posterior distributions, with PINAW values below 9.4\% for all parameters, may indicate a degree of overconfidence in the predicted uncertainty, as also suggested by the posterior distributions shown in Figure~\ref{fig:posterior_bs}. Since the posteriors were sensibly narrow, CRPS values remained low despite the observed miscalibration.

Considering SANDI results on synthetic data, MDNs achieved lower MdAE values than NFs for all parameters except $f_{in}$ (Table ~\ref{tab:brain_metrics}). 
The in vivo Bland--Altman analysis further showed good agreement between the predicted and reference measurements for the Ball--Stick model, whereas greater disagreement was observed for the SANDI model, particularly for $f_{in}$ and $D_{in}$. For SANDI, the RMSE of the reconstructed signal was lower for MDN than for NF, indicating better agreement between the MDN-predicted and measured signals. This indicates that the additional flexibility provided by the NF architecture did not consistently translate into improved parameter estimation or marginal probabilistic predictions. In particular, the competitive performance of MDNs in the presence of multimodal and highly uncertain posteriors suggests that mixture-based parameterizations can provide a sufficiently expressive representation for several of the posterior structures encountered in the investigated dMRI models.

An important practical consideration emerging from these results is the trade-off between posterior flexibility and computational cost. NFs provide a highly expressive framework for modelling complex posterior distributions, but this increased flexibility comes at the expense of substantially higher computational requirements. In the present experiments, MDNs required approximately four times less training time than NFs, while achieving comparable and, in some cases, superior performance. The choice between the two architectures should therefore not be regarded as universally optimal, but rather as dependent on the characteristics of the biophysical model, the complexity of the resulting posterior distribution, and the computational resources available.

Overall, the different behaviours observed across the investigated biophysical models highlight the importance of systematically evaluating probabilistic DNNs rather than assuming that greater model flexibility will necessarily lead to improved performance. The results demonstrate that MDNs can provide accurate and well-characterized marginal probabilistic estimates across a range of dMRI inverse problems, while offering a substantially lower computational cost than NFs. At the same time, the heterogeneous behaviour observed for the brain models highlights the importance of considering posterior complexity and parameter identifiability when selecting a probabilistic architecture.

To encourage further research, we release the code used for synthetic data generation, model training, and evaluation, facilitating future exploration of different probabilistic DNNs and their application to a wider range of dMRI models.

\subsection{Limitations and Future Research}
One limitation of the current work is that all UQ metrics (i.e. MISCAL, PINAW, and CRPS) are evaluated using the marginal posterior distributions of individual parameters. Consequently, the evaluation does not directly assess the quality of the joint posterior or determine whether dependencies between parameters are accurately captured. Future work could address this limitation by incorporating multivariate evaluation metrics, such as joint coverage of credible regions (e.g., 2D coverage), to assess the calibration of the joint posterior. Furthermore, the MDN implementation in this work assumes a diagonal covariance structure, limiting its ability to explicitly represent correlations between parameters within each mixture component. An interesting direction of future research is to investigate the use of MDNs with full covariance matrices to characterize interparameter dependencies and represent the joint posterior distribution.

Considering the relevance of uncertainty-aware parameter estimation, several other broader research directions merit investigation. Expanding validation to additional tissue types and pathological conditions would establish the robustness and generalizability of these probabilistic approaches across diverse clinical applications. Comparative studies should also investigate whether these probabilistic approaches provide differential sensitivity in characterizing and discriminating healthy versus pathological tissue, establishing their diagnostic value across clinically relevant scenarios.

Considering that Ball-Stick and SANDI showed lower calibration performance compared with muscle models, future research could investigate additional strategies to improve the reliability of uncertainty estimates. One promising direction is the adoption of Conformal Prediction approaches \cite{angelopoulos2023conformal}, which provide distribution-free calibration guarantees by using an additional calibration set to adjust the prediction intervals produced by a probabilistic model. Such approaches could complement probabilistic DNNs by improving the reliability of the estimated uncertainty intervals without requiring modifications to the underlying neural architecture.

Moreover, an interesting direction involves exploiting epistemic uncertainty through active sequential approaches to improve the efficiency and robustness of probabilistic dMRI fitting. Active sequential approaches \cite{griesemer2024active} can iteratively adapt the simulation strategy by allocating additional simulations to the most informative regions of the parameter space, rather than relying on uniform sampling from the prior distribution. This adaptive strategy would be particularly beneficial for complex biophysical models characterized by strong parameter degeneracies and limited identifiability, where conventional uniform sampling can be suboptimal in some cases \cite{gyori2022training}.

\section{Conclusion}

In conclusion, we systematically evaluated probabilistic deep learning approaches for dMRI parameter estimation across a diverse range of biophysical models describing skeletal muscle and brain microstructure. By comprehensively assessing both predictive accuracy and the quality of uncertainty estimates, we highlighted the trade-offs between different probabilistic neural architectures, including their computational efficiency. Across the investigated models, probabilistic DNNs achieved parameter estimation accuracy comparable to deterministic approaches while additionally providing uncertainty estimates. Although NFs offer greater expressive flexibility, MDNs achieved comparable, and in some cases superior, performance at substantially lower computational cost. Overall, our results demonstrate the potential of probabilistic DNNs for uncertainty-aware dMRI parameter estimation and provide practical insights into the selection of neural posterior estimators. By providing a comprehensive assessment of these networks together with openly available implementations, we hope to facilitate the broader adoption, benchmarking, and further development of probabilistic fitting methods across a wide range of diffusion MRI applications.

\section*{Acknowledgments}

This work was partially funded by the Italian MUR under the program PRIN 2022 (project NINFEA 2022MXW52Y - CUP B53C24006690006).

\section*{Code Availability}
The code is publicly available at: https://github.com/Bio-SimPro-Lab/Probabilistic\_DNN\_dMRI.git

\bibliography{MRM-AMA.bib} 

\end{document}